\documentclass[aps, prl, amsmath, superscriptaddress,preprintnumbers,twocolumn]{revtex4-2}
\usepackage{graphicx}
\usepackage{dcolumn}
\usepackage{bm}
\usepackage{amsmath}
\usepackage{subfigure}
\usepackage{amsfonts}
\usepackage[svgnames]{xcolor}
\usepackage{appendix}
\usepackage{multirow}
\usepackage{booktabs}
\usepackage{tabularx}
\usepackage[colorlinks,
            linkcolor=blue, filecolor=blue, urlcolor= blue, citecolor=blue, ]{hyperref}
\usepackage{amsthm}
\usepackage{setspace}
\usepackage[T1]{fontenc}
\usepackage{extarrows}
\usepackage{lineno}

\usepackage[percent]{overpic}
\usepackage{dsfont}
\usepackage{floatrow}
\usepackage{physics}
\usepackage{CJKutf8}

\renewcommand{\I}{\mathbb{I}}
\newcommand{\phii}[0]{\hat{\Phi}}

\def\mcc{\mathcal{C}}

\def\mce{\mathcal{E}}

\def\mcl{\mathcal{L}}

\def\mcp{\mathcal{P}}

\def\mcr{\mathcal{R}}

\newcommand{\prlsection}[1]{{\em {#1}.---~}}

\makeatletter
\renewcommand{\@biblabel}[1]{[#1]} 
\makeatother

\begin{document}

\title{Towards Reliable Bosonic Quantum Error Correction: A Theory of Code Reliability}
\author{Yuan-De Jin}
\thanks{These authors contributed equally to this work.}
\affiliation{State Key Laboratory of Semiconductor Physics and Chip Technologies, Institute of Semiconductors, Chinese Academy of Sciences, Beijing 100083, China}
\affiliation{Center of Materials Science and Opto-Electronic Technology, University of Chinese Academy of Sciences, Beijing 100049, China}

\author{Ze-Qun Pan}
\thanks{These authors contributed equally to this work.}
\affiliation{State Key Laboratory of Semiconductor Physics and Chip Technologies, Institute of Semiconductors, Chinese Academy of Sciences, Beijing 100083, China}
\affiliation{Center of Materials Science and Opto-Electronic Technology, University of Chinese Academy of Sciences, Beijing 100049, China}

\author{Wen-Long Ma}
\email{wenlongma@semi.ac.cn}
\affiliation{State Key Laboratory of Semiconductor Physics and Chip Technologies, Institute of Semiconductors, Chinese Academy of Sciences, Beijing 100083, China}
\affiliation{Center of Materials Science and Opto-Electronic Technology, University of Chinese Academy of Sciences, Beijing 100049, China}


\date{\today }

\begin{abstract}
Bosonic quantum error correction (QEC) has reached the break-even point, yet a quantitative measure that directly connects the code structure and noise model to the logical lifetime in repeated QEC cycles is still lacking. Here we develop a reliability theory for bosonic QEC codes, where the reliability of a quantum memory is defined as the total weight of the quantum trajectories that remain in a survival subspace at all monitoring times. Under frequent monitoring, the reliability is governed by quantum Zeno dynamics and decomposes into the decay modes of the noise generator projected onto the survival subspace, which is spanned by the encoded state and its correctable error words. For a bosonic code correcting up to $K$ excitation losses, we analytically show that the unreliability agrees with the process infidelity of a single QEC cycle to leading order, both given by the probability of losing $K+1$ excitations. Under repetitive QEC, the reliability bounds the normalized process fidelity from below and directly gives the logical lifetime when the fidelity decay is single-exponential. We numerically demonstrate these relations for rotation-symmetric bosonic codes, with the unencoded physical qubit as a benchmark.

\end{abstract}
\maketitle
\prlsection{Introduction} Bosonic quantum error correction (QEC) offers a promising route to reducing the hardware overhead of quantum information processing by encoding quantum information in the infinite-dimensional Hilbert space of harmonic oscillators \cite{chuang1997,cochrane1999,cai2021,brady2024,terhal2020,liu2026b,singh2026b}, such as microwave modes in circuit quantum electrodynamics \cite{haroche2020b,blais2021c,pietikainen2024b}. This enlarged Hilbert space provides flexibility for designing QEC codes with different encoding structures and error resistance mechanisms. Over the past decades, several families of bosonic QEC codes have been proposed and experimentally realized, including cat codes \cite{leghtas2013,puri2019b,gravina2023b,hann2025b}, binomial codes \cite{michael2016,grimsmo2020}, and Gottesman-Kitaev-Preskill (GKP) codes \cite{gottesman2001, grimsmo2021}, together with their multimode generalizations~\cite{royer2022b,xu2024,lin2023b}. Bosonic QEC has been among the first approaches to reach and surpass the break-even point \cite{ofek2016}, with the cat code logical qubit lifetime beyond that of the physical qubit. This milestone was subsequently achieved with binomial and GKP codes \cite{ni2023,sivak2023}, and more recently with autonomous QEC, which replaces syndrome measurement and feedback by engineered drives and dissipation \cite{ni2026,sun2026}. Further experimental advances include universal control of individual logical qubits \cite{hu2019}, autonomous correction of excitation loss \cite{gertler2021}, and the concatenation of cat qubits with a repetition code to suppress both bit and phase flip errors \cite{guillaud2019b,putterman2025}.

With several bosonic code families now operating at or beyond break-even, a central question is to quantify and compare the protection they offer in practical settings. The exact or approximate Knill-Laflamme  (KL) condition tells whether a set of errors is correctable, without quantifying the performance \cite{knill1997,beny2010}. A widely-used quantitative benchmark is the process (entanglement) fidelity of the QEC channel \cite{schumacher1996,NoteProcess}, maximized over all recovery operations by semidefinite programming \cite{reimpell2005,fletcher2007}. Using this benchmark, single-mode bosonic codes under excitation loss have been evaluated and compared \cite{albert2018}, but the numerically costly optimization has to be repeated for every code and loss strength. 

Recently, Ref.~\cite{zheng2024} introduced a near-optimal channel fidelity, which can be computed directly from the QEC matrix used in the KL condition and provides tight two-sided bounds on the optimal fidelity without recovery optimization, enabling analytical and numerical studies of bosonic codes with hundreds of average excitations. Despite these advances, fidelity-based measures primarily characterize the recoverability of logical information at a given evolution time, rather than the survival history of a logical qubit. However, experiments often characterize quantum memories through logical lifetimes extracted from repeated QEC cycles~\cite{ofek2016,ni2023,sivak2023,hu2019}. Therefore, it is highly desirable to have a QEC performance measure that satisfies the following conditions: (i) it is determined only by the code structure and the noise model, without relying on the numerically optimized recovery operations; (ii) it can directly estimate the logical lifetime over the whole storage history, providing direct guidance to QEC experiments.

The recently developed quantum reliability theory provides a suitable framework for this purpose~\cite{cui2023,li2025}. It extends classical reliability theory to quantum systems by defining the reliability of a monitored system as the weight of its survival trajectories, i.e., the trajectories that stay in a prescribed survival subspace at every monitoring time. Such reliability theory generalizes the two-time fidelity to the whole storage history and requires no recovery operation. So far, the theory has been applied only to simple qubit codes~\cite{cui2023}, and whether it can be formulated for bosonic codes remains open. Moreover, it is important to clarify the relation between fidelity-based measures and quantum reliability.

\begin{figure}
\centering
\includegraphics[width=\linewidth]{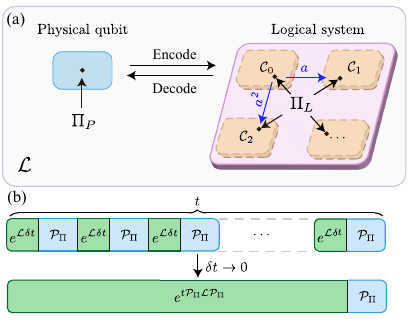}
\caption{Schematic illustration of the Zeno framework for quantum reliability. (a) The physical qubit, with survival projector $\Pi_P$, is encoded into a logical system. The survival subspace of the logical system, with projector $\Pi_L$, is spanned by the logical state in the code space $\mathcal{C}_0$ and its error words in the correctable error subspaces $\mathcal{C}_1,\mathcal{C}_2,\dots$. Both systems are subject to the same Markovian noise described by the Lindbladian $\mathcal{L}$. (b) Monitoring sequence for the reliability. Over a total time $t$, the system alternately evolves under $e^{\mathcal{L}\delta t}$ and is projected by $\mathcal{P}_{\Pi}(\cdot)=\Pi(\cdot)\Pi$, with $\Pi=\Pi_P$ or $\Pi_L$. In the Zeno limit $\delta t\to0$ with fixed $t$, the sequence reduces to the projected evolution $e^{t\mathcal{P}_{\Pi}\mathcal{L}\mathcal{P}_{\Pi}}$ followed by the projection $\mathcal{P}_{\Pi}$.
}
\label{fig:framework}
\end{figure}

In this paper, we develop a reliability theory for bosonic QEC codes. We first show that, for a Markovian memory under frequent monitoring, the reliability defined in Ref.~\cite{cui2023} is governed by quantum Zeno dynamics in the survival subspace, which we take as the span of the encoded state and its correctable error words. For a bosonic code correcting up to $K$ excitation losses, we solve the reliability of a maximally entangled state analytically and show that, for a single QEC cycle, $1-R$ agrees with the process infidelity to leading order, both given by the probability of losing $K+1$ excitations. Under repetitive QEC, the reliability bounds the normalized process fidelity from below and gives the logical lifetime when the fidelity decay is single-exponential.  Finally, we numerically verify these relations for binomial codes.

Before introducing our results, we first summarize the concept of quantum reliability formulated in Ref.~\cite{cui2023}. We consider a quantum memory monitored at times $t_1<t_2<\cdots<t_f$ by the same projective measurement with $\{\Pi,\Pi^{\perp}=\mathbb{I}-\Pi\}$, where $\Pi$ ($\Pi^{\perp}$) corresponds to the projector onto the survival (failure) subspace. Each measurement yields a survival or failure outcome, so the memory has $2^f$ possible quantum trajectories. If the memory evolves under a general quantum channel $\mathcal{E}_k$ between $t_{k-1}$ and $t_k$, then the reliability of the monitored quantum memory at $t_k$ is the weight of the trajectory that survives the first $k$ measurements, i.e., 
\begin{equation}\label{eq:generalWeight}
R(t_k)=\mathrm{Tr}\bigl[\mathcal{P}_{\Pi}\mathcal{E}_k\cdots \mathcal{P}_{\Pi}\mathcal{E}_1(\rho_0)\bigr],
\end{equation}
with $\mathcal{P}_{\Pi}=\Pi(\cdot)\Pi$. Since $\mathcal{E}_k$ is trace preserving and $\mathcal{P}_\Pi$ is trace nonincreasing, the reliability is nonincreasing in time, $R(t_{k+1})\le R(t_k)$~\cite{cui2023,li2025}. 

\prlsection{Zeno framework for quantum reliability}
\label{sec:zeno}
We first present a unified framework for quantum reliability of generic QEC codes based on quantum Zeno dynamics. In QEC,  encoding maps the state of a physical qubit $\ket{\phi}=d_0\ket{0}+d_1\ket{1}$ with $|d_0|^2+|d_1|^2=1$ to the logical state $\ket{\psi_L}=d_0\ket{0_L}+d_1\ket{1_L}$, where the code words $\ket{0_L}$ and $\ket{1_L}$ span the code space $\mcc_0$ in a larger Hilbert space whose redundancy enables the correction of errors [Fig.~\ref{fig:framework}(a)].
For a given QEC code, a set of errors $\{E_j\}_{j=0}^{K}$ with $E_0=\I$ is correctable if and only if it satisfies the KL condition: $\bra{\mu_L}E_j^{\dagger}E_k\ket{\nu_L}=m_{jk}\delta_{\mu\nu}$, where $\mu,\nu\in\{0,1\}$ and $m_{jk}$ are entries of a Hermitian matrix $m$ that is independent of the code words.  Diagonalizing $m$ recombines the errors into $\{\tilde E_j\}_{j=0}^{K}$ with $\bra{\mu_L}\tilde E_j^{\dagger}\tilde E_k\ket{\nu_L}=m_j\delta_{jk}\delta_{\mu\nu}$. The error words $\ket{\psi_j}=\tilde E_j\ket{\psi_L}/\sqrt{m_j}$ are then orthonormal, each lying in the error subspace $\mathcal{C}_j=\mathrm{span}\{\tilde E_j\ket{0_L},\tilde E_j\ket{1_L}\}$. We take the survival subspace of the logical system to be the span of these error words, with projector  $\Pi_L=\sum_{j=0}^{K }\ket{\psi_j}\bra{\psi_j}$. As a benchmark without encoding, the survival subspace of the physical qubit is spanned solely by $\ket{\phi}$, with $\Pi_P=\ket{\phi}\bra{\phi}$. 

Between two measurements, the memory undergoes Markovian open quantum dynamics $\mce_k=e^{(t_k-t_{k-1})\mcl}$ with the Lindbladian
\begin{equation}\label{eq:Lindblad}
\mcl(\rho)=\sum_{v}\Bigl(L_v\rho L_{v}^{\dagger}-\frac{1}{2}\{L_{v}^{\dagger}L_{v},\rho\}\Bigr),
\end{equation}
where $L_{v}$ are the jump operators of the noise.
For a fixed survival subspace with projector $\Pi$ ($\Pi=\Pi_P$ or $\Pi_L$) monitored at the interval $\delta t$, Eq.~\eqref{eq:generalWeight} gives $R(k\delta t)=\Tr[(\mathcal{P}_{\Pi}e^{\mathcal{L}\delta t})^{k}\rho_0]$ [Fig.~\ref{fig:framework}(b)]. We focus on frequent monitoring, in which $\delta t$ is short compared with the time scales of the evolution. In the Zeno limit, i.e., a constant total time $t=n\delta t$ with $n\to \infty$ and $\delta t\to 0$, we can invoke the quantum Zeno dynamics for generic quantum operations~\cite{burgarth2020}, which gives $(\mathcal{P}_{\Pi}e^{\delta t\mathcal{L}})^{n}\to \mathcal{P}_{\Pi}e^{t\mathcal{P}_{\Pi}\mathcal{L}\mathcal{P}_{\Pi}}$ [see Sec. S1A of the Supplemental Materials (SM) for details]. Hence, up to a correction of $O(\delta t)$, the reliability is given by the trace of the projected generator,
\begin{equation}\label{eq:Zeno}
R(t)\approx \Tr\bigl[e^{t\mathcal{P}_{\Pi}\mathcal{L}\mathcal{P}_{\Pi}}\rho_0\bigr]=\sum_i c_i\,e^{-\nu_i t},
\end{equation}
where the second equality holds when the projected generator $\mathcal{P}_{\Pi}\mathcal{L}\mathcal{P}_{\Pi}$ is diagonalizable (see Sec. S1B of the SM for non-diagonalizable projected generator), $-\nu_i$ is its eigenvalue with right (left) eigenoperators $r_i$ ($l_i$) normalized as $\mathrm{Tr}(l_i^{\dagger}r_j)=\delta_{ij}$, and $c_i=\mathrm{Tr}(r_i)\mathrm{Tr}(l_i^{\dagger}\rho_0)$ satisfies $\sum_i c_i=1$. For a generic code that corrects multiple single-jump errors under Eq.~\eqref{eq:Lindblad}, i.e., $\{E_j\}=\{\I,L_1,\ldots,L_K\}$, the linear term in the short-time expansion of Eq.~\eqref{eq:Zeno} vanishes, and $1-R(t)$ is of order $t^2$, determined by the two-jump states $L_vL_u\ket{\psi_L}$ outside the survival subspace (see End Matter).

For bosonic codes, the dominant error is excitation loss, described by the jump operator $L=\sqrt{\kappa}a$, where $a$ is the annihilation operator of the bosonic mode and $\kappa$ is the loss rate. Here, we consider a code capable of correcting up to $K$ excitation losses, for which the relevant error operators are $E_j=a^j$ with $j=0,1,\dots,K$. We assume that the KL matrix of the code is diagonal, i.e., $\bra{\mu_L}a^{\dagger j}a^{k}\ket{\nu_L}=m_j\delta_{jk}\delta_{\mu\nu}$ with $0\le j,k\le K$ and $m_0=1$, so that no recombination is needed and the error words are simply $\ket{\psi_j}=a^j\ket{\psi_L}/\sqrt{m_j}$. The survival subspace then has dimension $K+1$, and the reliability is a sum of the decay modes of $\mathcal{P}_{\Pi_L}\mcl\mathcal{P}_{\Pi_L}$ on this subspace. In contrast, for a physical qubit stored in the two lowest Fock states, $\Pi_P$ is one-dimensional, and Eq.~\eqref{eq:Zeno} gives a single-exponential decay $R_P(t)=e^{-\kappa Mt}$ with $M=\bra{\phi}a^{\dagger}a\ket{\phi}-|\bra{\phi}a\ket{\phi}|^2=|d_1|^4$. Below we solve the reliability of the logical system explicitly and compare the reliability with the process fidelity, where the comparison uses the maximally entangled state, so that the physical qubit has $M=1/2$ and $R_P(t)=e^{-\kappa t/2}$ (see Sec. S2A of the SM for details).

\prlsection{Relation to process fidelity} We now establish the relation between the reliability and the process fidelity, which is the standard performance measure of a QEC code and its recovery. The process fidelity of the logical channel $\Phi$ equals the entanglement fidelity $F_e=\bra{\Psi}\Phi\otimes\mathcal{I}(\ket{\Psi}\bra{\Psi})\ket{\Psi}$ of the maximally entangled state $\ket{\Psi}=(\ket{0_L}\ket{0_R}+\ket{1_L}\ket{1_R})/\sqrt{2}$ with $\ket{\cdot_R}$ being the state of a noiseless reference qubit. To compare the two measures in the same way, we evaluate the reliability for the initial state $\ket{\Psi}$, whose error words $\ket{\Psi_j}=a^{j}\ket{\Psi}/\sqrt{m_j}$ span the survival subspace $\Pi_L=\sum_{j=0}^{K}\ket{\Psi_j}\bra{\Psi_j}$. 

We first solve the reliability for such code in the Zeno limit. Since $a\ket{\Psi_j}=\sqrt{\lambda_{j}}\ket{\Psi_{j+1}}$ with $\lambda_{j}=m_{j+1}/m_j$ and $\rho_0=\ket{\Psi}\bra{\Psi}$, the projected generator $\mathcal{P}_{\Pi_L}\mathcal{L}\mathcal{P}_{\Pi_L}$ creates no coherence between different error words when acting on $\rho_0$. Then the Zeno dynamics in Eq.~\eqref{eq:Zeno} reduces to a set of rate equations for the populations $p_j(t)=\bra{\Psi_j}\rho_Z(t)\ket{\Psi_j}$ with $\rho_Z=e^{t\mathcal{P}_{\Pi_L}\mathcal{L}\mathcal{P}_{\Pi_L}}\rho_0$. We obtain (see Sec. S2B of the SM)
\begin{equation}\label{eq:rate}
    \dv{p_j}{t}=\kappa(-\lambda_j p_j +\lambda_{j-1}p_{j-1}),
\end{equation}
where $j=0,...,K$,  $p_{-1}=0$ and $p_j(0)=\delta_{j0}$. The rate equation above describes a sequential loss process: $p_j(t)$ is the probability of having lost exactly $j$ excitations, and the survival subspace is left only through the $(K+1)$th loss, $\mathrm{d}R/\mathrm{d}t=-\kappa\lambda_K p_K(t)$. The reliability $R(t)=\sum_{j=0}^{K}p_j(t)$ is thus the probability that no more than $K$ excitations have been lost under Zeno monitoring. Equation~\eqref{eq:rate} can be solved by Laplace transform, as shown in the End Matter. From the short-time expansion with $\kappa t\ll 1$, we have
\begin{equation}\label{eq:1-r}
    1-R(t)= \frac{m_{K+1}}{(K+1)!}(\kappa t)^{K+1}+O\left[(\kappa t)^{K+2}\right],
\end{equation}
which means that the loss of reliability is the probability of losing $K+1$ excitations to leading order.

We then evaluate the process fidelity of  a QEC cycle, which consists of an evolution time $t$ followed by a recovery operation $\mcr$, i.e., $\Phi_t=\mcr e^{t\mcl}$. The lossy bosonic channel can be decomposed as $e^{t\mcl}(\rho)=\sum_{l}A_l\rho A_l^{\dagger}$, where $A_l=[(1-e^{-\kappa t})^{l}/l!]^{1/2}e^{-\kappa ta^{\dagger}a/2}a^{l}$ is the Kraus operator for losing $l$ excitations with probability $q_l=\bra{\Psi}A_l^{\dagger}A_l\ket{\Psi}$, and $A_0$ describes the no-jump evolution.  We consider the recovery operation that corrects the no-jump evolution and up to $K$ excitation losses \cite{michael2016}, i.e., it maps each subspace $A_l\mcc_0$ with $l\le K$ back to the code space, while all the other events are mapped into the code space to ensure $\mcr$ to be trace-preserving. With the KL condition, the events with $l\leq K$ contribute $q_l$ to the fidelity up to a correction of $O[(\kappa t)^{K+2}]$, as illustrated in Sec.~S3 of the SM, while the lowest order of uncorrectable error is $(\kappa t)^{K+1}$ with a probability of $q_{K+1}\approx {m_{K+1}}(\kappa t)^{K+1}/{(K+1)!}$. Comparing with Eq.~\eqref{eq:1-r}, we obtain $1-F_e(t)\approx 1-R(t)\approx q_{K+1} $, which holds up to a correction of $O[(\kappa t)^{K+2}]$. Thus, the analysis above shows that the reliability in the Zeno limit coincides with the process fidelity for a single QEC cycle to the leading order, with both limited by the probability of losing $K+1$ excitations. 

\prlsection{Reliability and process fidelity under repetitive QEC} In experiments, the lifetime of a logical qubit is extracted by repeating the QEC cycle $n$ times and fitting the process fidelity with an exponential function. We now show that such a decay is fully determined by the spectrum of the single-cycle channel $\Phi_t=\mcr e^{t\mcl}$ and relate the decay to quantum reliability.

We first consider the process fidelity. Since the recovery operation returns the bosonic mode to the code space at the end of each cycle, $\Phi_t$ maps a logical state to another logical state, i.e., it is a quantum channel on the logical qubit, $\Phi_t(\rho)=\sum_kM_k\rho M_k^{\dagger}$, with $\{M_k\}$ being a set of $2\times2$ Kraus operators. As a linear map on the four-dimensional operator space of the logical qubit, $\Phi_t$ can be represented by a $4\times4$ matrix $\phii_t=\sum_k M_k\otimes M_k^*$ in the vectorized operator space, whose four eigenvalues form the channel spectrum. The trace-preserving property ensures a unit eigenvalue, so we denote the spectrum as $\{1,e^{-\gamma_1t},e^{-\gamma_2t},e^{-\gamma_3t}\}$, with $\gamma_i$ being the decay rate of the $i$th mode. Thus, $n$ repetitive cycles are described by $\phii_t^n$ with the spectrum $\{1,e^{-n\gamma_1t},e^{-n\gamma_2t},e^{-n\gamma_3t}\}$. Since $F_e(t)=\sum_k|\Tr(M_k)|^2/4=\Tr\phii_t/4$, the process fidelity after $n$ cycles is $F_e(nt)=\Tr\phii^n_t/4=(1+\sum_ie^{-n\gamma_it})/4$, and we define a normalized fidelity as $\tilde F_e(nt)=[4F_e(nt)-1]/3=\sum_i e^{-\gamma_i nt}/3$.

For a direct comparison with the process fidelity, we then consider the reliability under the same repetitive QEC cycles. The survival trajectories after evolution time $t$ are assumed to be fully recovered, and thus the survival weights of sequential cycles multiply as $R(nt)=R^n(t)=e^{-n\gamma_Rt}$ with $\gamma_R=-\ln R(t)/t$. We now relate the two decays. For a single cycle, the relation $1-F_e(t)\approx 1-R(t)$ gives $\sum_i(1-e^{-\gamma_it})\approx 4[1-R(t)]$, i.e., $\sum_i\gamma_i\approx 4\gamma_R$, so the reliability determines the total decay rate of the three modes of the process fidelity. We obtain
\begin{equation}
    \tilde F_e(nt)=\frac{1}{3}\sum_{i=1}^{3}e^{-\gamma_i nt}\ge e^{-\sum_i\gamma_i nt/3}\approx R^{4/3}(nt),
\end{equation}
in which the equality holds if the three decay rates are equal. When the measured decay is well fitted by a single exponential \cite{hu2019,ofek2016}, we have $\tilde F_e(nt)\approx R^{4/3}(nt)$, and the reliability directly gives the logical lifetime.  For a multi-exponential decay, the logical lifetime can be defined as $1/\Gamma$ from the initial decay of the average channel fidelity, $[1+\tilde F_e(nt)]/2\approx 1-\Gamma nt/2$, where $\Gamma=\sum_i\gamma_i/3$ is the effective depolarization rate \cite{sivak2023}. The reliability then gives $\Gamma\approx4\gamma_R/3$, while $R^{4/3}(nt)$ remains a lower bound on $\tilde F_e(nt)$ at longer times.

\prlsection{Examples} 
We now apply our framework to the family of $N$-fold rotation-symmetric codes~\cite{grimsmo2020}. An $N$-fold rotation-symmetric code occupies the $+1$ eigenspace of $e^{i2\pi\hat n/N}$ with $\hat n=a^{\dagger}a$~\cite{grimsmo2020}, and its code words take the form
\begin{equation}\label{eq:codewords}
\ket{\mu_N}=\sum_{k=0}^{\infty}f_{(2k+\mu)N}\ket{(2k+\mu)N},
\end{equation}
where $\mu\in\{0,1\}$ and the coefficients $f_{kN}$ are specified by the code. Thus $\ket{0_N}$ and $\ket{1_N}$ contain only the Fock states with $n=0$ and $n=N$ (mod $2N$), respectively, and each excitation loss lowers $n$ by one. For $0\le j,k\le N-1$, the states $a^{j}\ket{\mu_N}$ and $a^{k}\ket{\nu_N}$ therefore have no shared Fock component unless $j=k$ and $\mu=\nu$. If, in addition, $m_j=\bra{\mu_N}a^{\dagger j}a^{j}\ket{\mu_N}$ is independent of $\mu$, a rotation-symmetric code satisfies the diagonal KL condition $\bra{\mu_N}a^{\dagger j}a^{k}\ket{\nu_N}=m_j\delta_{jk}\delta_{\mu\nu}$ assumed above and corrects up to $K=N-1$ excitation losses, which can be detected through the excitation number modulo $N$ \cite{li2017,jin2025}.
Here we focus on the binomial code with the code word~\cite{michael2016}
\begin{equation}
\ket{\mu^{\rm bin}_{N,J}}=\sum_{k=0}^{\lfloor (J-\mu)/2\rfloor}\sqrt{\frac{1}{2^{J-1}}\binom{J}{2k+\mu}}\ket{(2k+\mu)N},
\end{equation}
which satisfies the above condition on $m_j$ exactly for $J\ge N$ and has the mean excitation number $\bar n=JN/2$. We take $J=N$ in the following, so that $\bar n=N^{2}/2$.

\begin{figure}
\centering
\includegraphics[width=\linewidth]{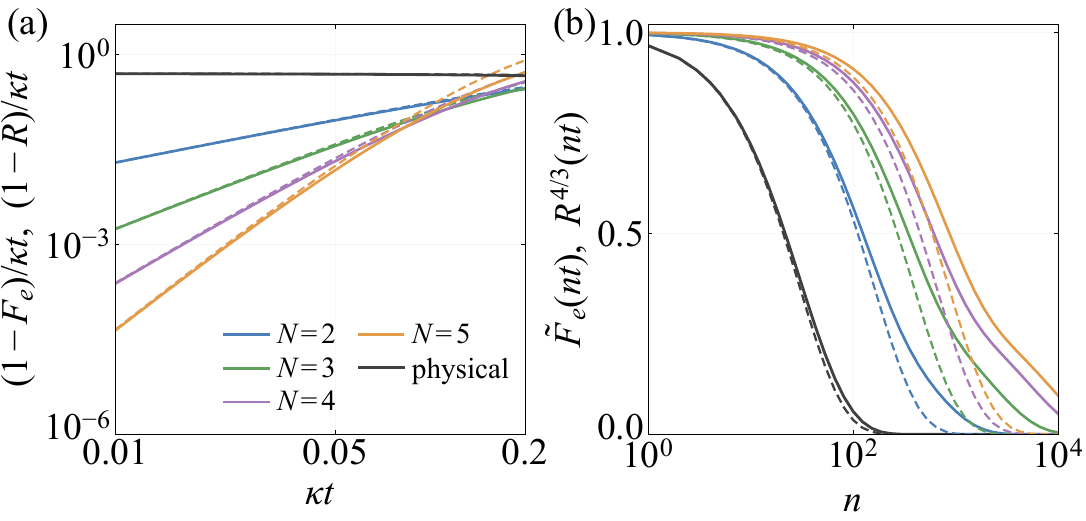}
\caption{
Comparison between the reliability and process fidelity of binomial codes with rotation orders $N=2$, 3, 4, and 5.
(a) Infidelity $1-F_e$ (solid lines) and unreliability $1-R$ (dashed lines) of a single QEC cycle, both normalized by $\kappa t$, as functions of the cycle duration $\kappa t$.
(b) Normalized process fidelity $\tilde F_e(nt)$ (solid lines) and and reliability $R^{4/3}(nt)$ (dashed lines) as functions of the number of QEC cycles $n$, with $R(nt)=R^n(t)$ and $\kappa t=0.05$.  The gray lines show the corresponding results for the physical qubit in the Fock states $\ket{0}$ and $\ket{1}$ without QEC, which serves as the benchmark.
}
\label{fig2}
\end{figure}

We first compare the unreliability $1-R$ and infidelity $1-F_e$ of the code for a single QEC cycle with $N=2$, $3$, $4$ and $5$ in Fig.~\ref{fig2}. For each $N$, the two quantities nearly coincide and scale as $(\kappa t)^{N}$ for $\kappa t\ll1$, as predicted by Eq.~\eqref{eq:1-r} with $K=N-1$. Beyond leading order, $1-R$ slightly exceeds $1-F_e$, and the two agree as $\kappa t\to0$.

We next consider repetitive QEC with a duration of $\kappa t=0.05$. For each $N$, $R^{4/3}(nt)$ lies below $\tilde F_e(nt)$ and reproduces its initial decay, consistent with $\sum_i\gamma_i\approx4\gamma_R$. At later times $\tilde F_e$ decays more slowly, because the three decay rates of $\Phi_t$ are unequal, so the lower bound becomes loose as $n$ grows. The encoding gain can be quantified by comparing the reliability decay with encoding to that without encoding (i.e., the reliability decay of the physical qubit). In Sec.~S4 of the SM, we perform extensive calculations for other rotation-symmetric codes.

\prlsection{Conclusions and outlooks}
We have developed a reliability theory for bosonic QEC codes based on quantum Zeno dynamics under frequent monitoring. By analytically solving the reliability decay of bosonic codes, we show that the reliability coincides with the process fidelity to leading order for a single QEC cycle of short duration. We further demonstrate that the reliability provides a lower bound on the process fidelity under repetitive QEC cycles, and directly gives the logical lifetime when the fidelity decay is single-exponential. The theory is numerically verified for rotation-symmetric codes. Since the reliability is determined only by the code structure and the noise model, without optimizing the recovery operation, it offers a unified and efficient criterion for comparing different bosonic codes.

The theory can be extended in the following directions. First, the framework can be directly extended to study the effects of other practical noise processes (e.g., dephasing or heating) on bosonic QEC, and to study the reliability of other bosonic code families such as GKP codes and concatenated bosonic codes \cite{vuillot2019b,noh2020b,zhang2021b,darmawan2021b,xu2023b}. Second, it is also interesting to extend the reliability theory to qubit-based QEC codes, such as surface codes \cite{gottesman1997stabilizer,google2025surface,fowler2012,googlequantumai2023,terhal2015a} and quantum low-density parity-check (qLDPC) codes \cite{breuckmann2021,girvin2023}. Moreover, since the survival subspace contains the correctable error words, the reliability may serve as a natural measure for error-transparent \cite{ma2020,vy2013,kapit2018,roy2026b} and path-independent operations \cite{ma2020a,ma2022,reinhold2020,Xu2024b}. 

We are deeply grateful to X.-W.J. for introducing the concept of quantum reliability to us, which directly inspired this project. The research is supported by the National Natural Science Foundation of China (No. 12574082, No. E31Q02BG), the Chinese Academy of Sciences (No. E0SEBB11, No. E27RBB11), Quantum Science and Technology-National Science and Technology Major Project (No. 2021ZD0302300) and Chinese Academy of Sciences Project for Young Scientists in Basic Research (YSBR-090).

\bibliography{refs}

\newpage

\section{End Matter}

\prlsection{Quantum reliability of generic QEC codes} We now derive the initial decay of the reliability for a code correcting the error set $\{\I,L_1,\ldots,L_K\}$, where the $L_v$ are the jump operators in Eq.~\eqref{eq:Lindblad}. For an arbitrary initial logical state $\ket{\psi_L}$, let $\Pi_L$ be the orthogonal projector onto the survival subspace spanned by $\{|\psi_L\rangle,L_1|\psi_L\rangle,\ldots,L_K|\psi_L\rangle\}$. 

In the Zeno limit, $\rho_Z'=\mcp_{\Pi_L}\mcl(\rho_Z)$ with $\rho_Z=\Pi_L\rho_Z\Pi_L$. Using $R(t)=\Tr[\rho_Z(t)]$, we obtain
\begin{equation}\label{eq:decay}
\begin{aligned}
        R'(t)&=\sum_v\Tr(L_v^\dagger \Pi_L L_v\rho_Z-L_v^\dagger L_v  \rho_Z)\\
        &=\sum_v\Tr[L_v^\dagger(\Pi_L-\mathbb{I})L_v\rho_Z].
\end{aligned}
\end{equation}
For $t=0$, we have $ R'(0)=\sum_v\bra{\psi_L} L_v^\dagger (\Pi_L-\I)L_v\ket{\psi_L}=0$. Differentiating Eq.~\eqref{eq:decay} at $t=0$, we find 
\begin{equation}
\begin{aligned}
    R''(0)&=\sum_{u,v}\Tr\{(\Pi_L-\I)L_v\Pi_L  L_u \ket{\psi_L}\bra{\psi_L} L_u^\dagger\Pi_L L_v^\dagger\}\\
    &=-\sum_{u,v}\|(1-\Pi_L)L_vL_u\ket{\psi_L}\|^2.
\end{aligned}
\end{equation}
Using $R(0)=1$, we finally obtain
\begin{equation}
    1-R(t)=\frac{t^2}{2}\sum_{u,v}\|(1-\Pi_L)L_vL_u\ket{\psi_L}\|^2+O(t^3).
\end{equation}
Thus, only the component of each two-jump state outside the survival subspace contributes to the quadratic decay.

\prlsection{Derivation of Eq.~\eqref{eq:1-r}}
We solve the rate equations~\eqref{eq:rate} by Laplace transform
\begin{equation}
    \bar p_j(s)=\int_0^{\infty}\dd t\,e^{-st}p_j(t).
\end{equation}
With the initial condition $p_j(0)=\delta_{j0}$, and using $\int_0^{\infty}\dd t\,e^{-st}\dot p_j=s\bar p_j-p_j(0)$, Eq.~\eqref{eq:rate} becomes $(s+\kappa\lambda_0)\bar p_0=1$ and $(s+\kappa\lambda_j)\bar p_j=\kappa\lambda_{j-1}\bar p_{j-1}$ for $1\le j\le K$. Iterating from $j=0$ and using $\prod_{i=0}^{j-1}\lambda_i=m_j/m_0=m_j$, we obtain
\begin{equation}\label{eq:pj_s}
\bar p_j(s)=\frac{\kappa^{j}m_j}{\prod_{i=0}^{j}(s+\kappa\lambda_i)}.
\end{equation}
Similarly, the Laplace transform of $\dd R/\dd t=-\kappa\lambda_K p_K$ with $R(0)=1$ gives $s\bar R(s)-1=-\kappa\lambda_K\bar p_K(s)$, i.e.,
\begin{equation}\label{eq:R_s}
\frac{1}{s}-\bar R(s)=\frac{\kappa\lambda_K\bar p_K(s)}{s}=\frac{\kappa^{K+1}m_{K+1}}{s\prod_{i=0}^{K}(s+\kappa\lambda_i)},
\end{equation}
where we have used $\lambda_K m_K=m_{K+1}$.  The short-time behavior with $\kappa t\ll1$ is determined by the large-$s$ behavior of Eq.~\eqref{eq:R_s}, i.e., $|s|\gg\kappa\lambda_i$. Expanding each factor $(s+\kappa\lambda_i)^{-1}=s^{-1}(1+\kappa\lambda_i/s)^{-1}$ in powers of $\kappa\lambda_i/s$, we have
\begin{equation}
    \frac{1}{s}-\bar R(s)=\frac{\kappa^{K+1}m_{K+1}}{s^{K+2}}\left[1+O(\kappa/s)\right].
\end{equation}
We then take inverse Laplace transform using $\int_0^{\infty}\dd t e^{-st}t^{n}/n!=1/s^{n+1}$, the leading term gives $m_{K+1}(\kappa t)^{K+1}/(K+1)!$, and each additional power of $1/s$ gives an additional power of $\kappa t$, so the correction is of order $(\kappa t)^{K+2}$, which yields Eq.~\eqref{eq:1-r}.

\end{document}


\title{Supplementary Material for ``Towards Reliable Bosonic Quantum Error Correction: A Theory of Code Reliability''}
\author{Yuan-De Jin}
\thanks{These authors contributed equally to this work.}
\affiliation{State Key Laboratory of Semiconductor Physics and Chip Technologies, Institute of Semiconductors, Chinese Academy of Sciences, Beijing 100083, China}
\affiliation{Center of Materials Science and Opto-Electronic Technology, University of Chinese Academy of Sciences, Beijing 100049, China}

\author{Ze-Qun Pan}
\thanks{These authors contributed equally to this work.}
\affiliation{State Key Laboratory of Semiconductor Physics and Chip Technologies, Institute of Semiconductors, Chinese Academy of Sciences, Beijing 100083, China}
\affiliation{Center of Materials Science and Opto-Electronic Technology, University of Chinese Academy of Sciences, Beijing 100049, China}

\author{Wen-Long Ma}
\email{wenlongma@semi.ac.cn}
\affiliation{State Key Laboratory of Semiconductor Physics and Chip Technologies, Institute of Semiconductors, Chinese Academy of Sciences, Beijing 100083, China}
\affiliation{Center of Materials Science and Opto-Electronic Technology, University of Chinese Academy of Sciences, Beijing 100049, China}

\date{\today }

\begin{abstract}
\end{abstract}
\maketitle
\tableofcontents

\section{Preliminaries of quantum Zeno dynamics}  
We first introduce some preliminaries about the quantum Zeno dynamics for generic quantum operations~\cite{burgarth2020}, use it to derive the reliability in the Zeno limit, and then decompose the result into the decay modes of the projected generator. 
\subsection{Zeno limit of the reliability}
Consider a quantum memory that undergoes the quantum operations $\mce_1,\mce_2,\dots$ and is projected onto the survival subspace with projector $\Pi$ after each operation. The reliability after $k$ steps is $R(t_k)=\mathrm{Tr}\bigl[\mathcal{P}_{\Pi}\mathcal{E}_k\cdots \mathcal{P}_{\Pi}\mathcal{E}_1(\rho_0)\bigr]$. Since the initial state lies in the survival subspace, $\mathcal{P}_{\Pi}(\rho_0)=\rho_0$, and $\mathcal{P}_{\Pi}^{2}=\mathcal{P}_{\Pi}$, we can place a projection on both sides of every operation and rewrite the reliability as
\begin{align}
R(t_k)=\mathrm{Tr}\bigl[\bigl(\mathcal{P}_{\Pi}\,\mce_k\mathcal{P}_{\Pi}\cdots\mathcal{P}_{\Pi}\,\mce_1\mathcal{P}_{\Pi}\bigr)\rho_0\bigr].
\end{align}
Each step is then a monitored operation $\mathcal{P}_{\Pi}\mce_k\mathcal{P}_{\Pi}$ that acts within the operator space of the survival subspace.

For the Markovian memory considered in the main text, each operation is a short evolution under the Lindbladian $\mcl$, i.e., $\mce_k=e^{\delta t\mcl}$ with the equal monitoring interval $\delta t=t_k-t_{k-1}$. Expanding a single monitored step in powers of $\delta t$, we have
\begin{align}
\mathcal{P}_{\Pi}e^{\delta t\mcl}\mathcal{P}_{\Pi}
=\mathcal{P}_{\Pi}+\delta t\,\mathcal{P}_{\Pi}\mcl\mathcal{P}_{\Pi}
+\tfrac12\delta t^{2}\,\mathcal{P}_{\Pi}\mcl^{2}\mathcal{P}_{\Pi}
+\mco(\delta t^{3}).
\end{align}
Taking the logarithm and using $\ln(1+x)=x-\tfrac12x^{2}+\mco(x^{3})$, we have
\begin{align}
\frac{1}{\delta t}\ln\bigl(\mathcal{P}_{\Pi}e^{\delta t\mcl}\mathcal{P}_{\Pi}\bigr)
&=\mathcal{P}_{\Pi}\mcl\mathcal{P}_{\Pi}
+\tfrac12\delta t
\bigl[\mathcal{P}_{\Pi}\mcl^{2}\mathcal{P}_{\Pi}
-\mathcal{P}_{\Pi}\mcl\mathcal{P}_{\Pi}\mcl\mathcal{P}_{\Pi}\bigr]
+\mco(\delta t^{2})
\nonumber\\[2pt]
&=\mathcal{P}_{\Pi}\mcl\mathcal{P}_{\Pi}
+\tfrac12\delta t\,
\mathcal{P}_{\Pi}\mcl(\mathcal{I}-\mathcal{P}_{\Pi})\mcl\mathcal{P}_{\Pi}
+\mco(\delta t^{2}),
\label{eq:log_expansion}
\end{align}
where the second line uses $(\mathcal{I}-\mathcal{P}_{\Pi})\mathcal{P}_{\Pi}=0$ and $\mathcal{P}_{\Pi}^{2}=\mathcal{P}_{\Pi}$ in
\begin{align}
\mathcal{P}_{\Pi}\mcl^{2}\mathcal{P}_{\Pi}
-\mathcal{P}_{\Pi}\mcl\mathcal{P}_{\Pi}\mcl\mathcal{P}_{\Pi}
=\mathcal{P}_{\Pi}\mcl(\mathcal{I}-\mathcal{P}_{\Pi})\mcl\mathcal{P}_{\Pi}.
\end{align}
The first correction therefore describes leaving the subspace and returning to it within one interval, and it is this term that the Zeno limit discards.

With $k=t/\delta t$, the monitored step is applied $k$ times. Equation~\eqref{eq:log_expansion} then gives
\begin{align}
\bigl(\mathcal{P}_{\Pi}e^{\delta t\mcl}\mathcal{P}_{\Pi}\bigr)^{k}
=\exp\Bigl[t\,\mathcal{P}_{\Pi}\mcl\mathcal{P}_{\Pi}
+\tfrac12t\,\delta t\,\mathcal{P}_{\Pi}\mcl(\mathcal{I}-\mathcal{P}_{\Pi})\mcl\mathcal{P}_{\Pi}
+\mco(t\delta t^{2})\Bigr].
\end{align}
The survival probability is the trace of this operator with the initial state. In the limit $\delta t\to0$ at fixed $t$ it reduces to the projected evolution, we obtain the result used in the main text
\begin{align}
R(t)=\mathrm{Tr}\bigl[e^{t\mathcal{P}_{\Pi}\mcl\mathcal{P}_{\Pi}}\rho_0\bigr]
+\mco(t\delta t).
\label{eq:zeno_limit}
\end{align}

\subsection{Spectral decomposition of the projected generator}
We then expand the reliability to decay modes. The projected generator $\mathcal{P}_{\Pi}\mcl\mathcal{P}_{\Pi}$ is generally not Hermitian, so its left and right eigenoperators can be different. If it is diagonalizable, we have
\begin{align}
\mathcal{P}_{\Pi}\mcl\mathcal{P}_{\Pi}\,r_i=-\nu_i\,r_i,
\qquad
\mathrm{Tr}\bigl(l_i^{\dagger}r_j\bigr)=\delta_{ij},
\label{eq:eigen}
\end{align}
where $-\nu_i$ is its eigenvalue with right (left) eigenoperators $r_i$ ($l_i$) normalized as $\mathrm{Tr}(l_i^{\dagger}r_j)=\delta_{ij}$. Then the Zeno dynamics of the initial state can be decomposed into different eigenmodes,
\begin{align}
e^{t\mathcal{P}_{\Pi}\mcl\mathcal{P}_{\Pi}}\rho_0
=\sum_i e^{-\nu_it}\,r_i\,\mathrm{Tr}\bigl(l_i^{\dagger}\rho_0\bigr),
\end{align}
and its trace gives the reliability,
\begin{align}
R(t)=\sum_i c_i\,e^{-\nu_it},
\qquad
c_i=\mathrm{Tr}(r_i)\,\mathrm{Tr}\bigl(l_i^{\dagger}\rho_0\bigr).
\label{eq:spectral}
\end{align}

Each mode carries the weight $c_i$, which factorizes into a property of the mode, $\mathrm{Tr}(r_i)$, and the overlap of the initial state with its left eigenoperator. The weights are not necessarily positive, because the projected generator is not Hermitian and the eigenoperators $r_i$ are not Hermitian either. The expansion still reproduces $\rho_0$ at $t=0$, so $\sum_i c_i=1$, and the long-time behavior is governed by the mode with the smallest $\nu_i$ as long as its weight does not vanish.

Some eigenvalues of the projected generator may be repeated. When the corresponding eigenoperators cannot be made orthogonal, the generator is defective and they form a Jordan chain. Let $-\nu_\alpha$ be a repeated eigenvalue of multiplicity $m_\alpha$ and let $r_{\alpha1},\ldots,r_{\alpha m_\alpha}$ be its chain,
\begin{align}
\mathcal{P}_{\Pi}\mcl\mathcal{P}_{\Pi}\,r_{\alpha j}=-\nu_\alpha r_{\alpha j}+r_{\alpha,j-1},
\qquad j=1,\ldots,m_\alpha,
\label{eq:jordan_chain}
\end{align}
with $r_{\alpha0}=0$. The left eigenoperators $l_{\alpha j}$ form a chain of the same length and are biorthogonal to the right ones. The spectral decomposition of the generator is then
\begin{align}
\mathcal{P}_{\Pi}\mcl\mathcal{P}_{\Pi}
=\sum_{\alpha}\sum_{j=1}^{m_\alpha}(-\nu_\alpha)\,r_{\alpha j}\,\mathrm{Tr}\bigl(l_{\alpha j}^{\dagger}\,\cdot\bigr)
+\sum_{\alpha}\sum_{j=2}^{m_\alpha}r_{\alpha ,j-1}\,\mathrm{Tr}\bigl(l_{\alpha,j}^{\dagger}\,\cdot\bigr).
\label{eq:jordan_spec}
\end{align}
The first sum is diagonal in the chain index. The second couples consecutive operators of a chain and vanishes when every chain has length one.

The exponential of Eq.~\eqref{eq:jordan_spec} is not a single exponential. On a chain of length $m_\alpha$,
\begin{align}
e^{t\mathcal{P}_{\Pi}\mcl\mathcal{P}_{\Pi}}r_{\alpha j}
=e^{-\nu_\alpha t}\sum_{i=0}^{j-1}\frac{t^{i}}{i!}\,r_{\alpha,j-i},
\label{eq:jordan_exp}
\end{align}
so a chain of length $m_\alpha$ contributes $e^{-\nu_\alpha t}$ times a polynomial of degree $m_\alpha-1$ to $R(t)$. The asymptotic rate remains $\nu_\alpha$.

For a chain of two this reduces to the elementary case. Eq.~\eqref{eq:jordan_chain} becomes $\mathcal{P}_{\Pi}\mcl\mathcal{P}_{\Pi}r_2=-\nu r_2+r_1$ and $\mathcal{P}_{\Pi}\mcl\mathcal{P}_{\Pi}r_1=-\nu r_1$, and Eq.~\eqref{eq:jordan_exp} gives $e^{t(-\nu I+N)}=e^{-\nu t}(I+tN)$. The pair therefore contributes $(c_1+c_2t)e^{-\nu t}$ to $R(t)$.

\section{Details in reliability of bosonic codes}
In this section, we apply the Zeno framework to a bosonic mode under excitation loss. We first derive the reliability of the unencoded physical qubit, which serves as the benchmark, and then derive the rate equations that govern the reliability of the logical qubit.

\subsection{Reliability of the physical qubit}
The physical qubit is encoded in the two lowest Fock states. A pure state of the mode reads $\ket{\phi}=d_0\ket{0}+d_1\ket{1}$ with $|d_0|^{2}+|d_1|^{2}=1$, and its survival projector is the one-dimensional $\Pi_P=\ket{\phi}\bra{\phi}$. The operator space of $\Pi_P$ is therefore one-dimensional, so the projected generator is a scalar and the reliability is a single exponential in the Zeno limit.

Under excitation loss, the Lindbladian has the single jump operator $L=\sqrt{\kappa}a$,
\begin{align}
\mcl(\rho)=\kappa\Bigl(a\rho a^{\dagger}-\tfrac12\{a^{\dagger}a,\rho\}\Bigr).
\label{eq:loss_gen}
\end{align}
For $\rho=\ket{\phi}\bra{\phi}$ the projected generator takes the value
\begin{align}
\mathrm{Tr}\bigl[\Pi_P\,\mcl(\rho)\bigr]
=\kappa\Bigl(\bigl|\bra{\phi}a\ket{\phi}\bigr|^{2}-\bra{\phi}a^{\dagger}a\ket{\phi}\Bigr)
=-\kappa M,
\end{align}
with
\begin{align}
M=\bra{\phi}a^{\dagger}a\ket{\phi}-\bigl|\bra{\phi}a\ket{\phi}\bigr|^{2}.
\label{eq:Mdef}
\end{align}
The reliability is therefore
\begin{align}
R_P(t)=e^{-\kappa Mt},
\label{eq:RP}
\end{align}
up to a correction of order $t\,\delta t$ that vanishes in the Zeno limit. For the two-level state the two terms of Eq.~\eqref{eq:Mdef} are $\bra{\phi}a^{\dagger}a\ket{\phi}=|d_1|^{2}$ and $\bigl|\bra{\phi}a\ket{\phi}\bigr|^{2}=|d_0|^{2}|d_1|^{2}$, so that
\begin{align}
M=|d_1|^{2}\bigl(1-|d_0|^{2}\bigr)=|d_1|^{4},
\end{align}
which is the expression given in the main text. The quantity $M$ is non-negative, and it vanishes only for $d_1=0$, which is the vacuum state that the loss leaves invariant.

The comparison with the process fidelity uses the maximally entangled state
\begin{align}
\ket{\Psi}=\frac{1}{\sqrt{2}}\bigl(\ket{0}\ket{0_R}+\ket{1}\ket{1_R}\bigr),
\label{eq:psiP}
\end{align}
for which $\Pi_P=\ket{\Psi}\bra{\Psi}$ acts on the joint space of the mode and the reference, while the loss acts on the mode alone. The projected generator is then the scalar
\begin{align}
\mathrm{Tr}\bigl[\Pi_P\,(\mcl\otimes\mathcal{I})(\Pi_P)\bigr]
=\kappa\Bigl(\bigl|\bra{\Psi}a\otimes\mathcal{I}\ket{\Psi}\bigr|^{2}
-\bra{\Psi}a^{\dagger}a\otimes\mathcal{I}\ket{\Psi}\Bigr)
=-\frac{\kappa}{2},
\end{align}
where the two expectation values follow from the maximally mixed reduced state of the mode, $\bra{\Psi}a^{\dagger}a\otimes\mathcal{I}\ket{\Psi}=1/2$ and $\bra{\Psi}a\otimes\mathcal{I}\ket{\Psi}=0$. This corresponds to $M=1/2$ in Eq.~\eqref{eq:Mdef}, and the reliability becomes
\begin{align}
R_P(t)=e^{-\kappa t/2},\qquad \tau_P=\frac{2}{\kappa},
\label{eq:tauP}
\end{align}
with $\tau_P$ defined by $R_P(\tau_P)=1/e$. This result serves as the benchmark shown by the gray lines in the Fig.~2 of the main text.

\subsection{Derivation of the rate equations}
For the logical qubit, the survival subspace is spanned by the error words $\ket{\Psi_j}=a^{j}\ket{\Psi}/\sqrt{m_j}$ with $m_j=\bra{\Psi}a^{\dagger j}a^{j}\ket{\Psi}$, and its projector is $\Pi_L=\sum_{j=0}^{K}\ket{\Psi_j}\bra{\Psi_j}$. This subspace contains all components in which at most $K$ excitations have been lost. Starting from $\rho_0=\ket{\Psi}\bra{\Psi}$, the state under Zeno monitoring is $\rho_Z(t)=e^{t\mathcal{P}_{\Pi_L}\mcl\mathcal{P}_{\Pi_L}}\rho_0$.

We introduce two useful relations from the definition of the error words and the KL condition. First, the annihilation operator maps each error word to the next one,
\begin{align}
a\ket{\Psi_j}
=\frac{a^{j+1}\ket{\Psi}}{\sqrt{m_j}}
=\sqrt{\frac{m_{j+1}}{m_j}}\,\ket{\Psi_{j+1}}
=\sqrt{\lambda_j}\,\ket{\Psi_{j+1}},
\label{eq:lowering}
\end{align}
with $\lambda_j=m_{j+1}/m_j$.  Second, the number operator is diagonal in the basis of the error words,
\begin{align}
\bra{\Psi_i}a^{\dagger}a\ket{\Psi_j}
=\frac{1}{\sqrt{m_im_j}}\bra{\Psi}a^{\dagger i+1}a^{j+1}\ket{\Psi}
=m_{i+1}\delta_{ij}\frac{1}{m_j}
=\lambda_j\delta_{ij},
\label{eq:diagon}
\end{align}
where the KL condition is used at order $j+1$, for $0\le i,j\le K$.

Using the relations above, the projected generator acts on a single error word as
\begin{align}
\mathcal{P}_{\Pi_L}\mcl\mathcal{P}_{\Pi_L}\bigl(\ket{\Psi_j}\bra{\Psi_j}\bigr)
=\kappa\lambda_j\bigl(\ket{\Psi_{j+1}}\bra{\Psi_{j+1}}-\ket{\Psi_j}\bra{\Psi_j}\bigr),
\label{eq:single_j}
\end{align}
for $0\le j\le K-1$. The projection matters because $\hat{n}\ket{\Psi_j}$ is not proportional to $\ket{\Psi_j}$. Only the part inside the error words survives, with the coefficient $\lambda_j$ of Eq.~\eqref{eq:diagon}. Both terms of Eq.~\eqref{eq:single_j} are diagonal, so no coherence is generated. For $j=K$ the first term lies outside $\Pi_L$ and is removed, and
\begin{align}
\mathcal{P}_{\Pi_L}\mcl\mathcal{P}_{\Pi_L}\bigl(\ket{\Psi_K}\bra{\Psi_K}\bigr)
=-\kappa\lambda_K\ket{\Psi_K}\bra{\Psi_K}.
\label{eq:last_j}
\end{align}
Since the initial state $\rho_0=\ket{\Psi_0}\bra{\Psi_0}$ is diagonal and the projected generator preserves this diagonal form, $\rho_Z(t)$ remains diagonal, $\rho_Z=\sum_jp_j\ket{\Psi_j}\bra{\Psi_j}$, with the populations $p_j=\bra{\Psi_j}\rho_Z\ket{\Psi_j}$. Substituting this form into Eqs.~\eqref{eq:single_j} and \eqref{eq:last_j}, we obtain the rate equations
\begin{align}
\frac{\mathrm{d}p_j}{\mathrm{d}t}
=\kappa\bigl(-\lambda_jp_j+\lambda_{j-1}p_{j-1}\bigr),
\end{align}
with $p_{-1}=0$ and $p_j(0)=\delta_{j0}$.
The reliability is the total population remaining in the survival subspace,
\begin{align}\label{eq:rate}
R(t)=\sum_{j=0}^{K}p_j(t),
\qquad
\frac{\mathrm{d}R}{\mathrm{d}t}=-\kappa\lambda_Kp_K(t),
\end{align}
where the second relation holds because the transfer terms between neighboring error words cancel in the sum. The survival subspace is therefore left only through the $(K+1)$th excitation loss.

Eq.~\eqref{eq:rate} is a closed linear system for the populations $\mathbf{p}=(p_0,\dots,p_K)^{T}$, $\dot{\mathbf{p}}=\kappa G\mathbf{p}$, where $G$ is the $(K+1)\times(K+1)$ lower-bidiagonal matrix with $G_{jj}=-\lambda_j$ and $G_{j+1,j}=\lambda_j$. It is the matrix of $\mathcal{P}_{\Pi_L}\mathcal{L}\mathcal{P}_{\Pi_L}$ on the diagonal operators $\{|\Psi_j\rangle\langle\Psi_j|\}$, so the decay rates in Eq.~\eqref{eq:spectral} are $\nu_j=\kappa\lambda_j$. If all $\lambda_j$ are distinct, $G$ is diagonalizable and the reliability is a sum of $K+1$ exponentials,
\begin{equation}
R(t)=\sum_{j=0}^{K}c_j e^{-\kappa\lambda_j t},\qquad c_j=\prod_{i\neq j}\frac{\lambda_i}{\lambda_i-\lambda_j},
\label{eq:S_hypoexp}
\end{equation}
which also follows from the decomposition of Eq.~(11) in the End Matter.

\section{Details in the relation between reliability and process fidelity}
In the main text, we have shown that the reliability coincides with the process fidelity of a single QEC cycle to the leading order, and bounds the normalized process fidelity under repetitive QEC from below. Here we derive the process fidelity of bosonic codes and provide the details of these relations.
\subsection{Decomposition of lossy bosonic channel}

The lossy channel is the solution of
\begin{align}
\frac{\mathrm{d}\rho}{\mathrm{d}t}
=\kappa\Bigl(a\rho a^{\dagger}-\tfrac12\{a^{\dagger}a,\rho\}\Bigr).
\label{eq:loss_me}
\end{align}
It takes the Kraus form $e^{t\mcl}(\rho)=\sum_lA_l\rho A_l^{\dagger}$ with
\begin{align}
A_l=\Bigl[\frac{(1-e^{-\kappa t})^{l}}{l!}\Bigr]^{1/2}
e^{-\kappa ta^{\dagger}a/2}a^{l}.
\label{eq:Al}
\end{align}

To verify Eq.~\eqref{eq:Al}, note that $A_0=I-\frac{\kappa t}{2}a^{\dagger}a+O(t^{2})$ and $A_1=\sqrt{\kappa t}\,a+O(t^{3/2})$ for short times, while the operators with $l\ge2$ are of order $t$. The Kraus sum then expands as
\begin{align}
\sum_lA_l\rho A_l^{\dagger}
=\rho+\kappa t\Bigl(a\rho a^{\dagger}-\tfrac12\{a^{\dagger}a,\rho\}\Bigr)+O(t^{2}),
\label{eq:shorttime}
\end{align}
so its derivative at $t=0$ is the generator $\mcl$. At general $t$ the same expansion holds with $t$ replaced by an infinitesimal increment, because $\frac{\mathrm{d}}{\mathrm{d}t}(1-e^{-\kappa t})=\kappa e^{-\kappa t}$ and $\frac{\mathrm{d}}{\mathrm{d}t}e^{-\kappa ta^{\dagger}a/2}=-\frac{\kappa}{2}a^{\dagger}a\,e^{-\kappa ta^{\dagger}a/2}$. The Kraus sum therefore solves Eq.~\eqref{eq:loss_me} at every $t$. Since Eq.~\eqref{eq:loss_me} is a linear first-order equation with a given initial condition, its solution is unique, so the Kraus sum is the channel $e^{t\mcl}$.

The Kraus operators satisfy the completeness relation
\begin{align}
\sum_{l}A_l^{\dagger}A_l=I.
\label{eq:complete}
\end{align}
To see this, note that $A_l^{\dagger}A_l=\frac{(1-e^{-\kappa t})^{l}}{l!}a^{\dagger l}e^{-\kappa ta^{\dagger}a}a^{l}$. Its diagonal element in the Fock state $\ket{m}$ is $\frac{m!}{l!(m-l)!}(1-e^{-\kappa t})^{l}e^{-\kappa t(m-l)}$, and summing over $l$ gives $[e^{-\kappa t}+(1-e^{-\kappa t})]^{m}=1$. The same element is the binomial probability of $l$ jumps out of $m$ excitations.

Equation~\eqref{eq:complete} shows that $q_l=\bra{\Psi}A_l^{\dagger}A_l\ket{\Psi}$ is a probability, and that $\sum_lq_l=1$. The operator $A_0=e^{-\kappa ta^{\dagger}a/2}$ describes the evolution without a jump, and the operators with $l\ge1$ describe $l$ jumps with the weight $(1-e^{-\kappa t})^{l}/l!$.

\subsection{Derivation of the process fidelity of a single QEC cycle}
The code space $\mcc_0$ is spanned by $\ket{0_N}$ and $\ket{1_N}$, and the loss of $l$ excitations maps it to the subspace
\begin{align}
\Pi_l=\sum_{\mu=0,1}\ket{e_{l\mu}}\bra{e_{l\mu}},
\qquad
\ket{e_{l\mu}}=\frac{A_l\ket{\mu_N}}{\|A_l\ket{\mu_N}\|},
\label{eq:errsub}
\end{align}
with $\|A_l\ket{\mu_N}\|^{2}$ the probability of $l$ losses for the code word $\ket{\mu_N}$. The states $\ket{e_{l\mu}}$ are normalized by construction. The KL condition of the main text gives
\begin{align}
\bra{e_{l\mu}}e_{l'\nu}\rangle=\frac{\bra{\mu_N}A_l^{\dagger}A_{l'}\ket{\nu_N}}{\|A_l\ket{\mu_N}\|\,\|A_{l'}\ket{\nu_N}\|}=\delta_{ll'}\delta_{\mu\nu},
\label{eq:orth}
\end{align}
so the subspaces with different $l$ are orthogonal, and the loss of $l$ excitations can be identified without ambiguity.

The recovery operation corrects the no-jump evolution and up to $K$ losses~\cite{michael2016}. It is the set of Kraus operators $\mcr_l=U_l\Pi_l$ with $l=0,\dots,K$, where $\Pi_l$ is the projector of Eq.~\eqref{eq:errsub} and $U_l$ is a unitary that maps $\ket{e_{l\mu}}$ to $\ket{\mu_N}$. The events with $l>K$ are counted as failures and give no Kraus operator on the code space.

The QEC cycle is the channel $\Phi_t=\mcr e^{t\mcl}$, with $\mcr(\rho)=\sum_{l=0}^{K}\mcr_l\rho\mcr_l^{\dagger}$. By Eq.~\eqref{eq:orth} the cross terms with $l\ne l'$ vanish, so the logical Kraus operators are $M_l=\mcr_lA_l$ restricted to the code space. The process fidelity is
\begin{align}
F_e=\frac{1}{4}\sum_{l=0}^{K}\bigl|\mathrm{Tr}\,M_l\bigr|^{2}
=\frac{1}{4}\sum_{l=0}^{K}\Bigl(\sum_{\mu=0,1}\|A_l\ket{\mu_N}\|\Bigr)^{2}.
\label{eq:Fe}
\end{align}

The two branches have equal norms up to $O[(\kappa t)^{2}]$, so $\|A_l\ket{0_N}\|+\|A_l\ket{1_N}\|=2\sqrt{q_l}+O[(\kappa t)^{2}]$ with $q_l=\bra{\Psi}A_l^{\dagger}A_l\ket{\Psi}$ of the main text. Then $F_e=\sum_{l\le K}q_l+O[(\kappa t)^{K+2}]$, and the infidelity becomes
\begin{align}
1-F_e=\sum_{l>K}q_l+O[(\kappa t)^{K+2}]=q_{K+1}+O[(\kappa t)^{K+2}],
\label{eq:oneminusFe}
\end{align}
because the term with $l=K+2$ is already of order $(\kappa t)^{K+2}$.

It remains to evaluate $q_{K+1}$. For the maximally entangled state, $q_l$ is the average over the two code words, $q_l=\frac{1}{2}\sum_{\mu=0,1}\|A_l\ket{\mu_N}\|^{2}$. Substituting Eq.~\eqref{eq:Al}, we obtain
\begin{align}
q_l=\frac{(1-e^{-\kappa t})^{l}}{l!}\bra{\Psi}a^{\dagger l}e^{-\kappa ta^{\dagger}a}a^{l}\ket{\Psi}=\frac{m_l}{l!}(\kappa t)^{l}+O[(\kappa t)^{l+1}],
\label{eq:ql}
\end{align}
with $m_l=\bra{\Psi}a^{\dagger l}a^{l}\ket{\Psi}$. Inserting this result with $l=K+1$ into Eq.~\eqref{eq:oneminusFe}, we arrive at
\begin{align}
1-F_e(t)=\frac{m_{K+1}}{(K+1)!}(\kappa t)^{K+1}+O[(\kappa t)^{K+2}],
\label{eq:Fe_leading}
\end{align}
which coincides with the leading-order unreliability $1-R(t)$ derived in the main text.

\section{Reliability of rotation-symmetric bosonic codes}

In the main text, we have numerically verified the relations between the reliability and the process fidelity for the binomial codes. In this section, we extend the calculations to other $N$-fold rotation-symmetric codes.

Following Ref.~\cite{grimsmo2020}, the code words in Eq.~(7) of the main text can be generated from a primitive state $\ket{\Theta}$ as
\begin{align}
\ket{\mu_N}=\mathcal{N}_\mu\sum_{m=0}^{2N-1}(-1)^{\mu m}e^{im\pi\hat n/N}\ket{\Theta},
\qquad \mu=0,1,
\label{eq:rot_general}
\end{align}
where $\mathcal{N}_\mu$ is the normalization constant. The sum over $m$ projects $\ket{\Theta}$ onto the Fock states with $n\equiv\mu N\pmod{2N}$, so that $\ket{\mu_N}$ takes the form of Eq.~(7) in the main text. Expanding $\ket{\Theta}=\sum_nc_n\ket{n}$, we obtain the coefficients $f_n=2N\mathcal{N}_\mu c_n$ in Eq.~(7).

\subsection{Cat code}
We first consider the cat code, whose primitive is a coherent state, $\ket{\Theta}=\ket{\alpha}$ with $\alpha>0$. Since $e^{im\pi\hat n/N}\ket{\alpha}=\ket{e^{im\pi/N}\alpha}$, Eq.~\eqref{eq:rot_general} gives
\begin{align}
\ket{\mu^{\rm cat}_{N,\alpha}}=\mathcal{N}_\mu\sum_{m=0}^{2N-1}(-1)^{\mu m}\ket{e^{im\pi/N}\alpha},
\label{eq:cat_words}
\end{align}
which shows a superposition of $2N$ coherent states equally spaced in phase by $\pi/N$.  Since a coherent state is an eigenstate of $a$, each excitation loss multiplies the $m$th component by its amplitude $\alpha e^{im\pi/N}$. After $N$ losses, the $m$th component acquires the factor $(\alpha e^{im\pi/N})^N=(-1)^m\alpha^N$, which is exactly the sign that exchanges the two code words,
\begin{align}
a^N\ket{\mu^{\rm cat}_{N,\alpha}}=\alpha^N\frac{\mathcal{N}_\mu}{\mathcal{N}_{1-\mu}}\ket{(1-\mu)^{\rm cat}_{N,\alpha}},
\label{eq:cat_aN}
\end{align}
where the normalization ratio approaches unity when the overlap between neighboring coherent states is negligible. This error therefore acts as a logical $X$. After $2N$ losses, all components acquire the same factor $\alpha^{2N}$, and the code word is unchanged.

The Fock components of $\ket{\mu^{\rm cat}_{N,\alpha}}$ satisfy $n\equiv\mu N\pmod{2N}$, so the number of losses modulo $N$ can be obtained by measuring the excitation number modulo $N$. The recovery has the Kraus operators $\mcr_l=U_l\Pi_l$ for $l=0,\dots,N-1$, where $\Pi_l$ projects onto the Fock states with $n\equiv-l\pmod N$ and $U_l$ maps the error words back to the code words. Since the recovery corrects up to $N-1$ losses, the loss of $N$ excitations in Eq.~\eqref{eq:cat_aN} is the lowest-order error that it cannot correct. Moreover, $a^N$ does not change the excitation number modulo $N$, so this error yields the same syndrome as no loss, and the recovery returns the state to the code space with a logical $X$ error. In addition, the recovery cannot fully undo the backaction of the loss. The factor $e^{-\kappa t\hat n/2}$ in the Kraus operators $A_l$ attenuates the two code words unequally, and this imbalance appears as a logical phase error $Z$ after the recovery.

\begin{figure}[t]
\includegraphics[width=\columnwidth]{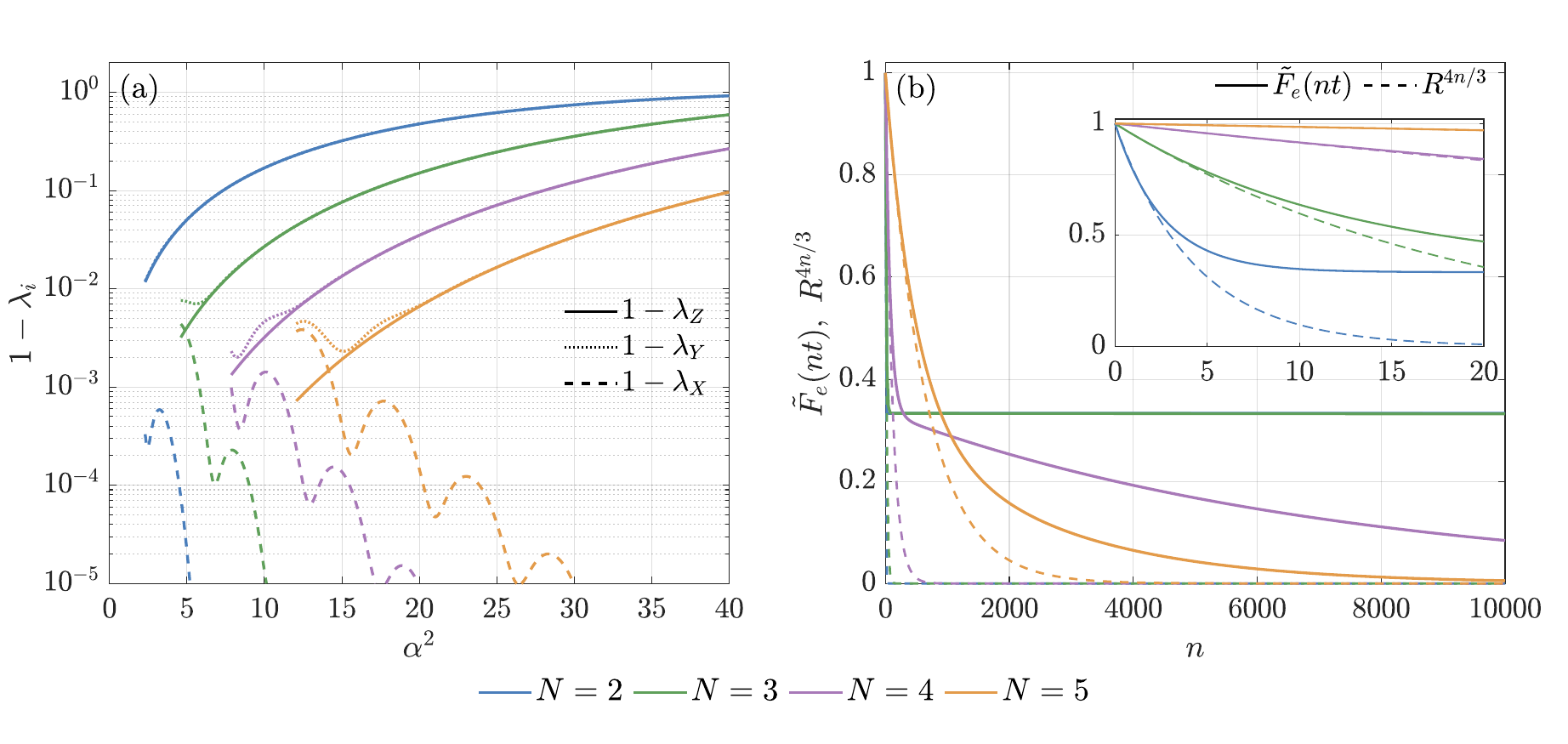}
\caption{Decay of the three logical Bloch components of the cat code and the comparison with the reliability. (a) The per-cycle decay $1-e^{-\gamma_it}$ against $\alpha^2$ for the cat codes with $N=2$, $3$, $4$, and $5$ at $\kappa t=0.05$. Solid, dotted, and dashed lines show $i=Z$, $Y$, and $X$, respectively. Each curve starts at the smallest $\alpha$ for which the overlap between neighboring coherent states falls below $10^{-2}$. (b) The normalized process fidelity $\tilde F_e(nt)$ after $n$ QEC cycles and the reliability prediction $R^{4n/3}$ in the Zeno limit, with an inset for the first twenty cycles. Colors label $N$ in both panels.}
\label{fig:cat_modes}
\end{figure}

In the regime where the probability of misidentifying a logical state is small and the overlap between neighboring coherent states is negligible, the channel formed by loss followed by recovery is well approximated  by a Pauli channel~\cite{li2017}
\begin{align}
\mathcal{E}(\rho)\approx (1-\epsilon_f-\epsilon_d)\rho+\epsilon_fX\rho X+\epsilon_dZ\rho Z.
\label{eq:cat_pauli}
\end{align}
To leading order in the mean number of lost excitations $\Delta=(1-e^{-\kappa t})\alpha^2$, the two probabilities become
\begin{align}
\epsilon_f\approx \frac{\Delta^N}{N!},
\qquad
\epsilon_d\approx 2\Delta\sin^2\frac{\pi}{2N}\,(1-\cos\theta)\,e^{-4\alpha^2\sin^2(\pi/2N)},
\label{eq:cat_scaling}
\end{align}
with $\theta=2\alpha^2\sin(\pi/N)+\pi/N$.

\begin{figure}[t]
\includegraphics[width=0.9\columnwidth]{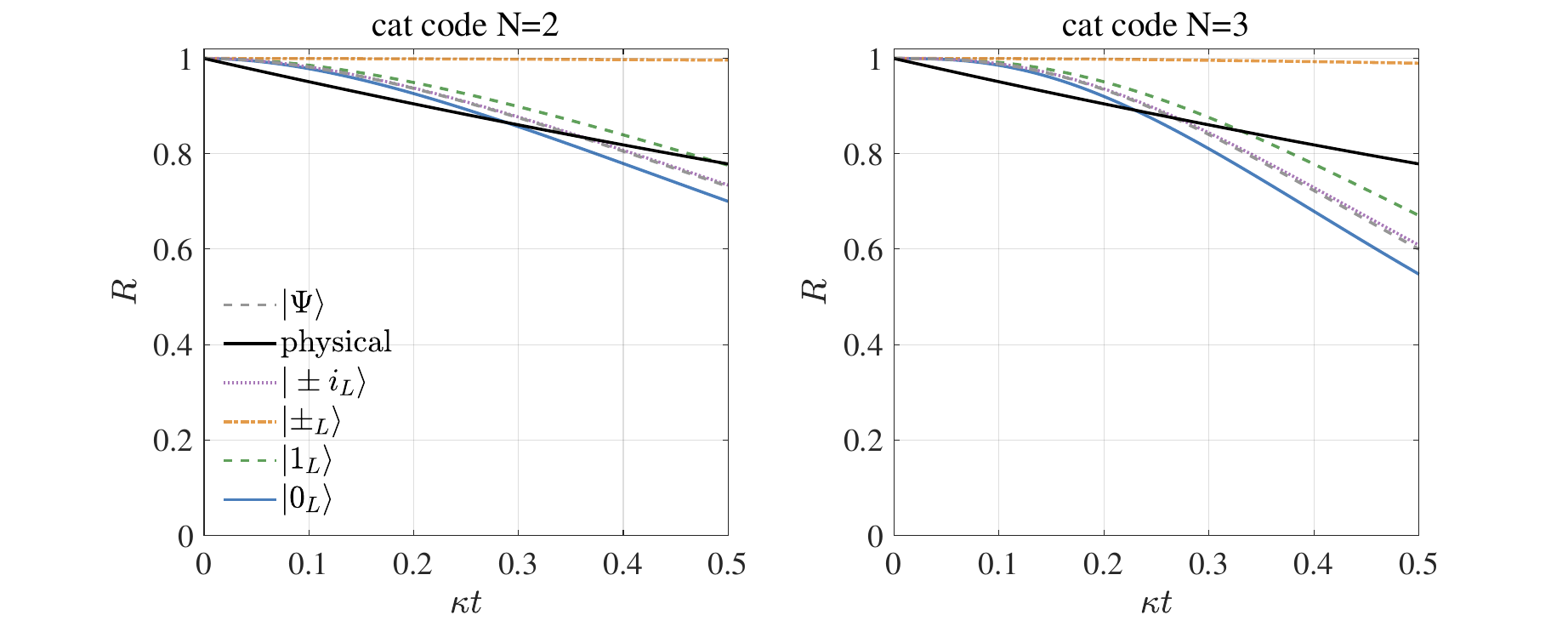}
\caption{Reliability of five initial states of the cat code with $N=2$ and $N=3$ under Zeno monitoring. Solid, dashed, dash-dotted, and dotted lines show $\ket{0_L}$, $\ket{1_L}$, $\ket{\pm_L}$, and $\ket{\pm i_L}$. The grey dashed line shows the maximally entangled state $\ket{\Psi}$ of the main text, and the black line shows the physical qubit in the same state.}
\label{fig:states}
\end{figure}

As a channel on the logical qubit, Eq.~\eqref{eq:cat_pauli} is diagonal in the Pauli basis, and its spectrum is $\{1,e^{-\gamma_Xt},e^{-\gamma_Yt},e^{-\gamma_Zt}\}$ with
\begin{align}
e^{-\gamma_Xt}=1-2\epsilon_d,
\qquad
e^{-\gamma_Yt}=1-2(\epsilon_f+\epsilon_d),
\qquad
e^{-\gamma_Zt}=1-2\epsilon_f.
\label{eq:cat_lambda}
\end{align}
The $Z$ component of the logical Bloch vector decays at the bit-flip rate, the $X$ component at the dephasing rate, and the $Y$ component at the sum of the two. For example, at $\alpha^2=15$ and $\kappa t=0.05$ the decay of the $Z$ component is $1-e^{-\gamma_Zt}=0.32$, $0.076$, $0.013$, and $1.9\times10^{-3}$ for $N=2$, $3$, $4$, and $5$, and the decay of the $X$ component is $1-e^{-\gamma_Xt}=2.1\times10^{-13}$, $3.3\times10^{-7}$, $1.4\times10^{-4}$, and $4.1\times10^{-4}$.

The two error probabilities depend on $\alpha$ in opposite ways, as shown in Fig.~\ref{fig:cat_modes}(a). Since $\Delta\propto\alpha^2$, Eq.~\eqref{eq:cat_scaling} shows that the bit-flip probability grows as $\epsilon_f\propto\alpha^{2N}$, whereas the dephasing probability decreases exponentially with $\alpha^2$ through the overlap $e^{-4\alpha^2\sin^2(\pi/2N)}$ between neighboring coherent states. The factor $1-\cos\theta$ further modulates $\epsilon_d$ periodically in $\alpha^2$ with the period $\pi/\sin(\pi/N)$. Near its zeros, the two code words have equal mean excitation numbers and the dephasing is suppressed to second order in $\Delta$, which gives the minima in Fig.~\ref{fig:cat_modes}(a)~\cite{li2017}. As a result, the three decay rates are well separated, and the separation is largest for the smallest $N$, which has the shortest correctable range and the strongest suppression of dephasing.

This separation of decay rates makes the inequality in Eq.~(6) of the main text loose, as shown in Fig.~\ref{fig:cat_modes}(b). The normalized process fidelity $\tilde F_e(nt)=(e^{-\gamma_Xnt}+e^{-\gamma_Ynt}+e^{-\gamma_Znt})/3$ is the arithmetic mean of the three modes, whereas the bound $e^{-\sum_i\gamma_int/3}$ is their geometric mean, and the two coincide only when the three decay rates are equal. 
For the reliability, Eq.~(5) of the main text with $K=N-1$ and $m_N\approx \alpha^{2N}$ gives $1-R(t)\approx (\kappa\alpha^2t)^N/N!$, which agrees with $\epsilon_f$ to leading order since $\Delta\approx \kappa\alpha^2t$. Hence $\sum_i(1-e^{-\gamma_it})=4(\epsilon_f+\epsilon_d)\approx 4[1-R(t)]$ for $\epsilon_d\ll\epsilon_f$, and $R^{4n/3}(t)\approx  e^{-4n\epsilon_f/3}$ follows the geometric mean. While once $n\approx 1/(2\epsilon_f)$, the two fast modes have decayed, and $\tilde F_e\approx  e^{-\gamma_Xnt}/3$ is set by the slow dephasing mode alone. It stays near $1/3$ over a large range when $\epsilon_d$ is strongly suppressed, while $R^{4n/3}$ keeps decaying. The cat code is thus an extreme case of the multi-exponential decay discussed in the main text, in which the reliability captures the initial decay of the process fidelity, set by the fast bit-flip modes, while exhibiting the limitation in long-term evolution.

Besides the maximally entangled state, we show the reliability of four logical states of the cat code in Fig.~\ref{fig:states} , including $\ket{0_L}$, $\ket{1_L}$, $\ket{\pm_L}=(\ket{0_L}\pm\ket{1_L})/\sqrt{2}$ and $\ket{\pm i_L}=(\ket{0_L}\pm i\ket{1_L})/\sqrt{2}$. We note that the states $\ket{\pm_L}$ decay much more slowly than the others, which can be understood from the lowest-order uncorrectable error, i.e., the loss of $N$ excitations. By Eq.~\eqref{eq:cat_aN}, $a^N$ acts as the logical $X$ on the code space up to a correction of order $e^{-2\alpha^2\sin^2(\pi/2N)}$, so that $a^N\ket{\pm_L}\approx\pm\alpha^N\ket{\pm_L}$. After $N$ losses, $\ket{\pm_L}$ thus returns to itself and remains in its survival subspace. In contrast, $a^N$ maps $\ket{0_L}$ ($\ket{1_L}$) to $\ket{1_L}$ ($\ket{0_L}$) and $\ket{\pm i_L}$ to $\ket{\mp i_L}$, so these states leave their survival subspaces. For the maximally entangled state, $(a^N\otimes\mathcal{I})\ket{\Psi}\approx\alpha^N(\ket{1_L}\ket{0_R}+\ket{0_L}\ket{1_R})/\sqrt{2}$ is orthogonal to $\ket{\Psi}$ and to all its error words, so its reliability follows the rate equations in Eq.~(4) of the main text, with the leading-order decay given by Eq.~(5). Therefore, $\ket{\Psi}$ and $\ket{\pm_L}$ give different lifetimes for the same code: the reliability of $\ket{\Psi}$, like the process fidelity, captures the logical $X$ error to which $\ket{\pm_L}$ are insensitive.

\begin{figure}[t]
\includegraphics[width=\columnwidth]{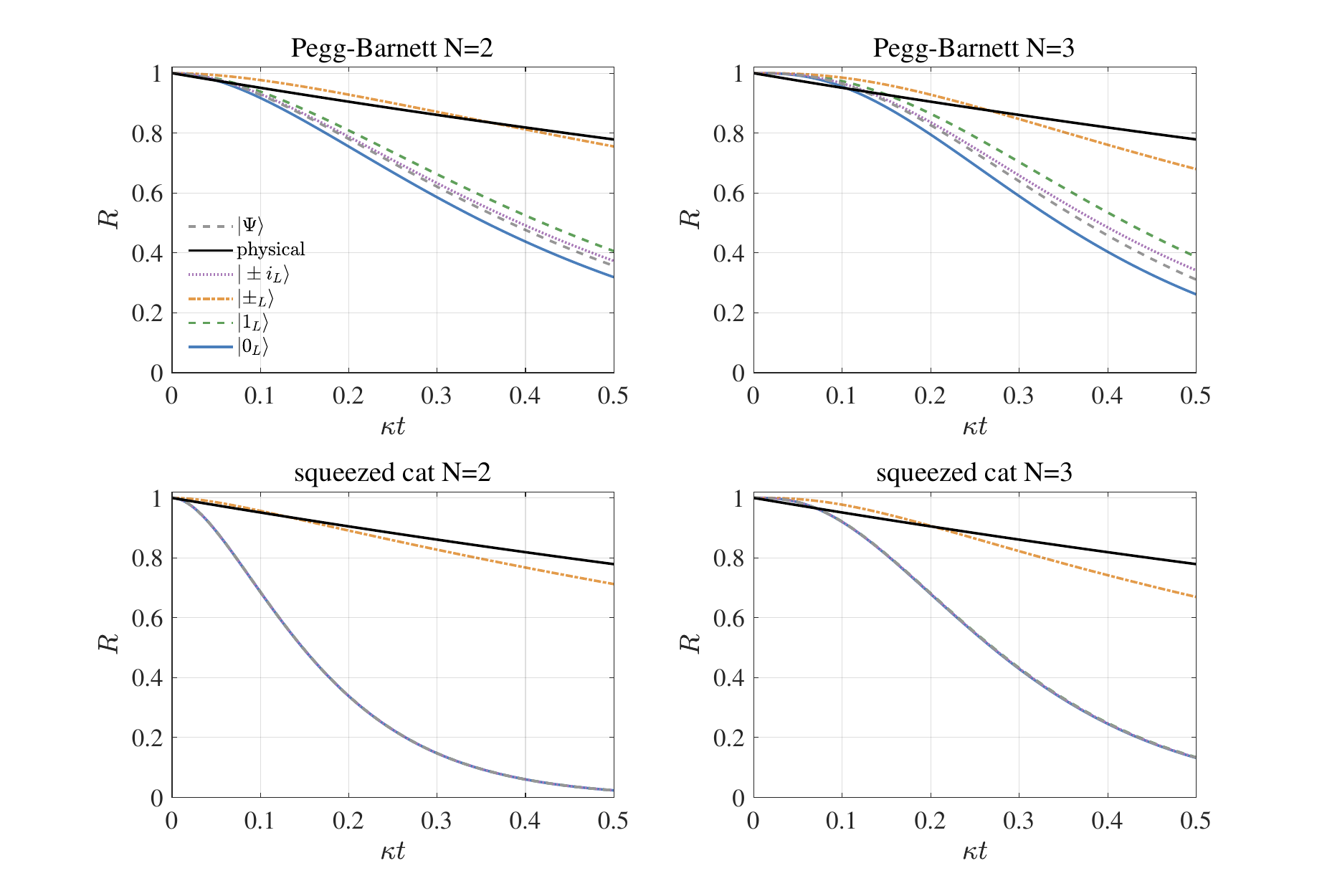}
\caption{Reliability of five initial states of the Pegg-Barnett and squeezed cat codes with $N=2$ and $N=3$ under Zeno monitoring. Solid, dashed, dash-dotted, and dotted lines show $\ket{0_L}$, $\ket{1_L}$, $\ket{\pm_L}$, and $\ket{\pm i_L}$. The grey dashed line shows the maximally entangled state $\ket{\Psi}$ of the main text, and the black line shows the physical qubit in the same state.}
\label{fig:others}
\end{figure}

\subsection{Other rotation-symmetric codes}
\label{app:other}

We further consider two other classes of rotation-symmetric codes, generated from Eq.~\eqref{eq:rot_general} with different primitives. 
The Pegg-Barnett code takes the truncated phase state
\begin{align}
\ket{\Theta}=\frac{1}{\sqrt{s}}\sum_{n=0}^{s-1}\ket{n}
\label{eq:pb_phase}
\end{align}
with cutoff $s$ as the primitive. Since its Fock coefficients are uniform, each code word is an equal-weight superposition of the Fock states of its class below the cutoff. For $s=2Nk+1$ with integer $k$, $\ket{0_N}$ occupies the $k+1$ levels $n=0,2N,\dots,2Nk$ and $\ket{1_N}$ occupies the $k$ levels $n=N,3N,\dots,(2k-1)N$, so that both code words have the mean excitation number $\bar n=Nk$.

The squeezed cat code takes the displaced squeezed state
\begin{align}
\ket{\Theta}=\hat{D}(\alpha)\hat{S}(r)\ket{0}
\label{eq:scat_primitive}
\end{align}
as the primitive, with real displacement $\alpha$ and real squeezing amplitude $r$. Since the rotation $e^{im\pi\hat n/N}$ in Eq.~\eqref{eq:rot_general} rotates the squeezing axis together with the displacement, each of the $2N$ components is squeezed along its own radial direction. The code reduces to the cat code for $r\to0$.

Both classes correct up to $K=N-1$ losses, so the survival subspace is again $K+1$ dimensional and the reliability is a sum of $K+1$ decay modes of the projected generator~\cite{grimsmo2020}. Figure~\ref{fig:others} shows the reliability of the five initial states for the two classes. The two groups found in Sec.~S4A reappear, as does the intermediate position of $\ket{\pm i_L}$, and the mechanism is the one identified there. The flatness of the curve of $\ket{\pm_L}$ is set by the overlap $\bra{\pm_L}a^N\ket{\pm_L}$, which ranges from $0.68$ to $1.00$ across the four classes. For the squeezed cat code the two code words have equal mean photon number, so the curves of $\ket{0_L}$, $\ket{1_L}$ and $\ket{\Psi}$ coincide.

\subsection{Comparison of the rotation-symmetric codes}
\label{app:compare}

\begin{figure}[t]
\includegraphics[width=\columnwidth]{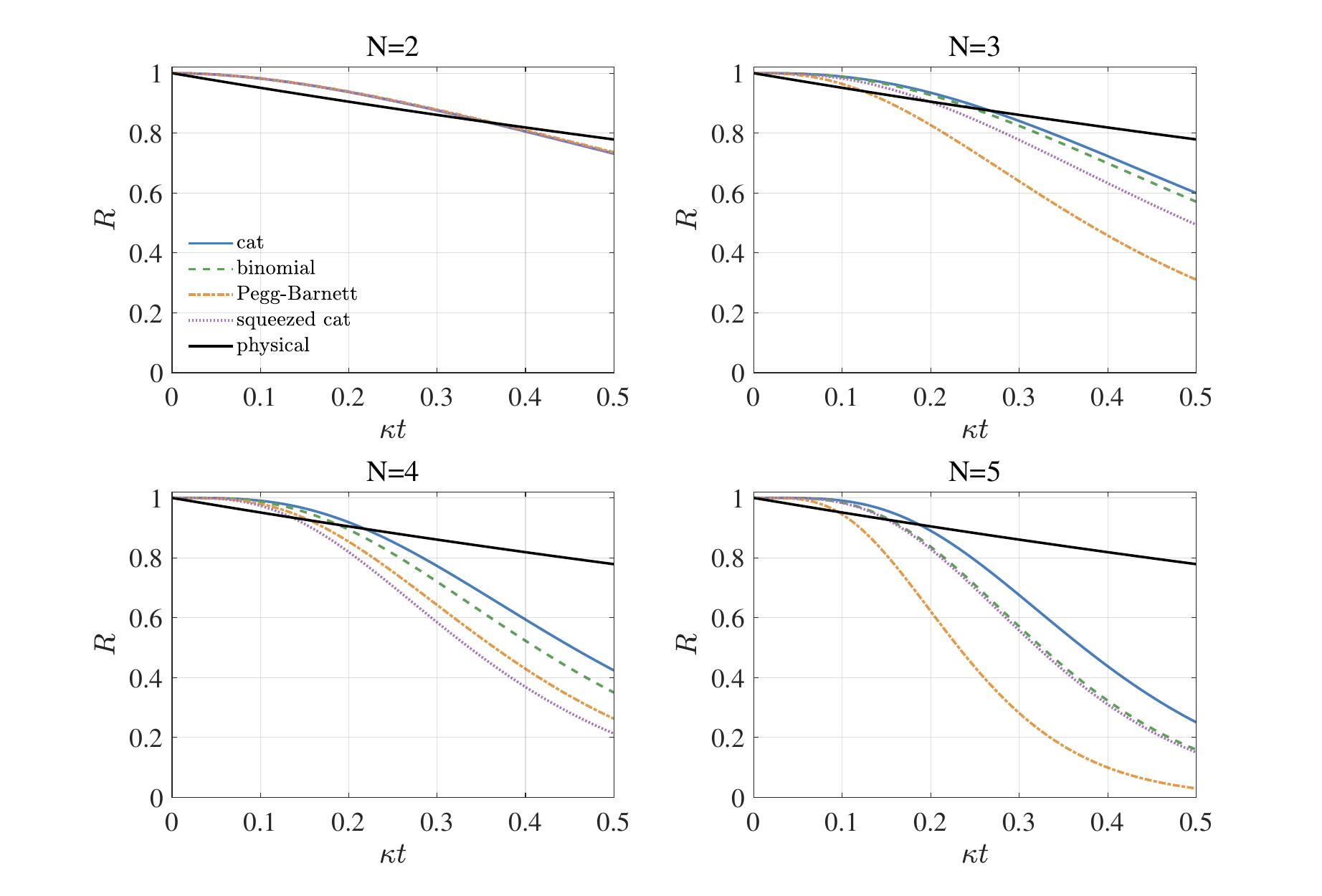}
\caption{Reliability of the maximally entangled state $\ket{\Psi}$ for four classes of rotation-symmetric codes with $N=2$, $3$, $4$, and $5$. Solid, dashed, dash-dotted, and dotted lines show the cat, binomial, Pegg-Barnett, and squeezed cat codes, respectively, and the black line shows the physical qubit in the same state. In each panel, the mean excitation number is fixed as given in the text, and the number of correctable losses is $K=N-1$.}
\label{fig:compare}
\end{figure}

We compare the reliability of the four classes together in Fig.~\ref{fig:compare}. For each $N$, we fix the mean photon number to $5.5$, $10.3$, $17.2$ and $26.2$, the values at which the cat code has equal mean photon number in its two code words. For $N=2$ the four curves nearly coincide, and the Pegg-Barnett code with $s=5$ is identical to the binomial code with $J=2$. The curves separate for larger $N$, with a spread at $\kappa t=0.2$ of $0.11$, $0.10$, and $0.27$ for $N=3$, $4$, and $5$, respectively, which reflects different $\lambda_j$ of the codes.


\bibliography{refs}